\documentclass[11pt,a4paper]{article}
\usepackage[margin=23mm,includefoot]{geometry}
\usepackage[T1]{fontenc}
\usepackage[utf8]{inputenc}
\usepackage{lmodern,microtype}
\usepackage{amsmath,amssymb,booktabs,tabularx,array,graphicx}
\usepackage[numbers,sort]{natbib}
\usepackage{caption}
\usepackage{enumitem}
\usepackage[colorlinks=true,linkcolor=black,citecolor=black,urlcolor=blue]{hyperref}
\setlist[itemize]{itemsep=1pt,topsep=3pt,leftmargin=1.5em}

\hypersetup{pdftitle={Dependencies Discovered During Work},pdfauthor={Azzeddine Ihsine and Sara Ihsine}}
\title{\textbf{Dependencies Discovered During Work:}\\[4pt]
Evidence from Public Jira Histories and a Replay of\\Declared, Readiness-Aware Development Paths}
\author{Azzeddine Ihsine \qquad Sara Ihsine\\[3pt]
\small Inovionix\\[2pt]
\small \texttt{azzeddine.ihsine@inovionix.com, sara.ihsine@inovionix.com}}
\date{}
\begin{document}
\maketitle
\begin{abstract}
A development roadmap that respects dependencies can only respect the dependencies it knows. We ask where dependency-related blocking comes from in real issue histories and how much of it a declared, readiness-aware development path could prevent. From the Public Jira Dataset (16 repositories, 2.7 million tickets) we classify 71{,}292 directed dependency links by when they were documented relative to the start of the dependent ticket. Among 13{,}056 dependent tickets, 3{,}734 started while a documented prerequisite was unfinished, but 4{,}457 acquired a link to an unfinished prerequisite only during the work, and in two thirds of those cases the prerequisite ticket did not yet exist when the work began. Compared like for like with tickets whose documented prerequisites were done, early starts complete more slowly (hazard ratio 0.80) and are blocked more often (odds ratio 2.5). We show that two natural comparisons get this wrong in opposite directions: a reference group that excludes tickets which later discover a dependency inflates the blocking odds ratio to 8.8, while a reference that mixes in tickets without documented dependencies hides the effect. Discovered dependencies raise the hazard of a blocked status by a factor of 2.2 when the prerequisite already existed and 3.1 when it was new, two thirds of these blocked statuses occur within two days of the link being recorded, and they account for 78.5\% of the recorded blocked time. These results hold when links recorded within an hour or a day of the start are counted as known. A replay of 150 project graphs with historical durations, capacity calibrated to the recorded lead times and hard dependency semantics shows that a readiness gate on documented dependencies removes 25\% of blocked work in progress, and that declaring at arrival the dependencies whose prerequisite already existed raises this to 44\%, whatever the quality of effort estimates. Adding ODP-style ranking removes 45\% [37, 53] of blocked work in the main replay and yields 5.5\% lower mean lead time, although the lead-time interval includes zero and the lead-time reduction does not persist with estimates learned only from earlier tickets. The remaining blocked time comes from prerequisites created after the work had started. An explicit development path organises the declared dependencies, while their early identification and a readiness check produce most of the operational benefit.
\end{abstract}

\section{Introduction}
A software feature can be high priority and still be impossible to finish. An integration may need an unfinished service, an interface may need an agreed API, and a test may need an environment that does not exist yet. Requirements engineering has long recognised that requirements are rarely independent: an industrial survey of release planning found interdependencies to be common and concentrated on a minority of requirements \citep{carlshamre2001}, and formulations of the next release problem include precedence relations among requirements from the start \citep{bagnall2001}. Value-based prioritisation and release-planning models treat these relations as feasibility constraints \citep{karlsson1997,svahnberg2010,yaseen2025}.

Dependencies are not only a planning concern. Studies of development teams describe technical, knowledge and resource dependencies that are often coordinated informally rather than recorded \citep{strode2016,desouza2008}. Work items that span several sites take longer than work done at a single site, largely because more people must coordinate \citep{herbsleb2003}, and gaps between the coordination that technical dependencies require and the coordination that actually takes place lower productivity and increase failures \citep{cataldo2008,cataldo2013}. Large-scale agile organisations rely on a broad set of mechanisms to manage dependencies between teams \citep{berntzen2023,vedal2021}. When a dependency is not handled, it shows up as waiting. Waiting and task switching are among the main forms of waste observed in software development \citep{sedano2017}, impediments of this kind are a recurrent obstacle in agile teams \citep{wiklund2013}, and interrupted tasks carry a resumption cost \citep{parnin2011,meyer2014,abad2018}. In issue trackers, tickets that block others take longer to resolve \citep{garcia2018}.

These strands of work share an assumption that is rarely tested: that the dependencies which matter are known when the work is planned. Planning methods, from release planning to precedence-constrained scheduling \citep{lawler1978,sidney1975,kolisch2006,hartmann2022}, take the dependency graph as an input. Reactive scheduling acknowledges that new information can invalidate a plan \citep{herroelen2004,herroelen2005}, but how often software dependencies appear only once work is under way, and how much of the blocking they cause, has not been measured on real development histories.

D-POAF separates the selection of Feature Blocks from their ordering. Its Optimal Development Path (ODP) builds a precedence-respecting order over the selected blocks from a declared dependency graph, ranking eligible blocks by a distance that combines value and effort-risk \citep{articleA,articleB,dpoafspec}. Such a path can only enforce the dependencies that were declared. Whether it helps teams avoid the situation practitioners fear most, discovering in the middle of the work that something else had to be done first, depends on how often dependencies are known in advance and on what happens when they are not.

This paper measures that directly on public issue histories. Each dependency link is placed in time relative to the start of the dependent ticket. A link documented before the start was \emph{known}. A link documented later was \emph{discovered}, either toward a prerequisite ticket that already existed when the work began, which a review at the start of a Wave could in principle have surfaced, or toward a prerequisite created after the work began, which no advance plan could contain. We ask three questions.
\begin{itemize}
\item[\textbf{RQ1}] How often do dependent tickets start with a known prerequisite unfinished, and how often does a dependency surface only during the work?
\item[\textbf{RQ2}] Which of these situations is associated with blocking and delay, when comparisons use only information available at the start of the work?
\item[\textbf{RQ3}] How much blocked work could a readiness gate, an upfront dependency review and ODP-style ranking prevent, and at what cost in lead time?
\end{itemize}

The contributions are the following. First, a classification of 71{,}292 links from 16 Jira repositories by their documentation time relative to the work, showing that discovered dependencies outnumber known unfinished ones. Second, a like-for-like estimate of the cost of starting before a documented prerequisite is done, together with two opposite comparison errors that respectively exaggerate and hide it. Third, evidence that blocked statuses and blocked time concentrate in discovered dependencies, robust to the timing threshold used to call a link known. Fourth, a replay with historical durations, calibrated capacity and hard dependency semantics, with no penalty chosen by the experimenter, that quantifies what each element of a declared development path prevents and what it cannot prevent.

\section{Related Work}
\subsection{Requirements interdependencies and release planning}
Carlshamre and colleagues analysed requirements from industrial release-planning cases and found that interdependencies were common, that a minority of requirements carried most of them, and that they strongly constrain which releases are feasible \citep{carlshamre2001}. The next release problem, introduced by Bagnall, Rayward-Smith and Whittley, models the selection of requirements under cost constraints with prerequisite relations among them \citep{bagnall2001}. Cost-value prioritisation \citep{karlsson1997} and the strategic release-planning models reviewed by Svahnberg et al. \citep{svahnberg2010} include dependencies as hard or soft constraints, and a recent review of prioritisation techniques identifies the handling of dependencies among the open issues of scalability \citep{yaseen2025}. All these approaches take the dependency relation as given at planning time. Our data measure how much of it is in fact available at that time.

\subsection{Dependencies and coordination in development teams}
Strode's taxonomy for agile projects distinguishes knowledge, task and resource dependencies and the practices teams use to manage them \citep{strode2016}. De Souza and Redmiles observed developers managing the impact of changes across components, often informally \citep{desouza2008}. Herbsleb and Mockus showed that work items involving several sites take longer than single-site work, and that the number of people involved and the need to communicate across sites explain much of the delay \citep{herbsleb2003}. The socio-technical congruence framework of Cataldo, Herbsleb and Carley relates coordination requirements derived from technical dependencies to productivity \citep{cataldo2008}, and gaps between required and actual coordination increase failures \citep{cataldo2013}. In large-scale agile development, Berntzen et al. identified 27 inter-team coordination mechanisms \citep{berntzen2023}, and Vedal et al. described how dependencies are managed across teams \citep{vedal2021}. These studies explain why dependencies matter. They do not quantify when, in the life of a work item, dependencies become known.

\subsection{Dependencies and blocking in issue trackers}
Issue trackers record dependencies as typed links. Public Jira datasets make it possible to study them at scale: the Jira repository dataset of Ortu et al. \citep{ortu2015} and the alternative dataset of Montgomery, Lüders and Maalej \citep{montgomery2022,publicjira}, which we use. Lüders, Bouraffa and Maalej analysed over 600{,}000 links of this dataset and found that dependency-type links are common and are used alongside many custom link types \citep{luders2022}. Valdivia Garcia, Shihab and Nagappan showed that blocking bugs take longer to fix than other bugs and that they can be predicted from bug report features \citep{garcia2018}. Our study adds the dimension of time: whether a link was recorded before or after the dependent work started, and whether its prerequisite existed at that moment.

\subsection{Waiting, flow and interruptions}
Lean software development treats waiting as waste. Sedano, Ralph and Péraire found waiting and multitasking among the main types of waste in an ethnographic study of software teams \citep{sedano2017}, and Wiklund et al. reported impediments as a recurrent obstacle in agile development \citep{wiklund2013}. Petersen and Wohlin proposed measures of flow based on the work in progress at each stage of development \citep{petersen2011}. By Little's law, the mean work in progress equals the throughput times the mean lead time \citep{little1961}, so blocked tickets that stay in progress lengthen lead time unless capacity grows. At the level of the individual developer, resuming an interrupted task requires effort \citep{parnin2011}, developers report task switching as harmful \citep{meyer2014}, and some interruptions are more disruptive than others \citep{abad2018}. A blocked status in Jira does not measure these costs, but it records that a ticket in progress could not advance.

\subsection{Scheduling with precedence constraints and uncertainty}
Sequencing with precedence constraints has exact methods for single-machine objectives \citep{lawler1978,sidney1975}. Resource-constrained project scheduling extends this to several resources \citep{hartmann2010,hartmann2022}, and Kolisch and Hartmann compared heuristics for it experimentally, from priority rules to metaheuristics \citep{kolisch2006}. Robust and reactive scheduling separates the baseline schedule from the repairs made when the project deviates from it \citep{herroelen2004,herroelen2005}. A discovered dependency is such a deviation. The companion ODP study evaluates the ordering rule on declared graphs \citep{articleB}. Here we ask what an ordering made from declared dependencies can achieve when part of the graph appears only during execution, and we replay it with priority rules on real histories.

\subsection{Time in observational studies}
When group membership depends on events after the start of follow-up, comparisons can be biased in either direction. In epidemiology this is known as immortal time bias \citep{suissa2008}, and target-trial emulation requires that eligibility and exposure be fixed at time zero \citep{hernan2016}. Section~\ref{sec:bias} shows that the same issue arises when tracker histories are compared, and that it can exaggerate the cost of an early start several times over.

\section{Concepts and Definitions}
\paragraph{Roadmap, knowledge and readiness.} Let $P(i)$ be the prerequisites of ticket $i$. A development path $\pi$ is precedence-valid for the declared graph if $u\in P_t(v)$ implies $\pi(u)<\pi(v)$, where $P_t$ is the set of prerequisites declared at time $t$. A readiness gate is a separate execution rule: $i$ may start only when every declared prerequisite is done. Neither rule constrains a prerequisite that has not been declared. We therefore distinguish three situations for a dependent ticket that starts at time $s$.
\begin{itemize}
\item \textbf{Known, unfinished.} A link documented at or before $s$ points to a prerequisite not done at $s$. A readiness gate would have prevented this start.
\item \textbf{Discovered, prerequisite existed.} The link is documented after $s$ and before the dependent is done, and the prerequisite ticket existed at $s$. A dependency review at the start could in principle have revealed it. We call these dependencies \emph{declarable}.
\item \textbf{Discovered, prerequisite new.} The link is documented after $s$ and the prerequisite ticket was created after $s$. This is work that did not exist when the plan was made. We call these dependencies \emph{emergent}.
\end{itemize}

\paragraph{Waves and tickets.} In D-POAF a Wave is a unit of verifiable progress and a governance container with its own scope, decision authority and proof obligations \citep{dpoafspec}. Jira tickets and Jira projects are not Waves, and nothing in this study observes D-POAF in use. The declaration of dependencies at the initialisation of a Wave is represented in the replay by a dependency review at the arrival of each ticket.

\section{Data and Measurement}\label{sec:data}
\paragraph{Source.} We use the anonymised Public Jira Dataset, version 7 \citep{publicjira,montgomery2022}, released under CC BY 4.0. It contains 2{,}686{,}223 tickets from 16 public Jira repositories with their status histories and issue links. The dump was restored locally and processed with an extraction script that reads each ticket's status transitions, its issue links and the changelog records in which links were added. No ticket text is used.

\paragraph{Links and their timing.} A link is retained when its phrase unambiguously states a direction, for example ``blocks'', ``is blocked by'', ``depends on'' or ``is required by''. The first documentation time of a link is the earliest changelog record, in either ticket, that adds the link. The start of a ticket is its first transition into an in-progress status, and its completion is its first transition into a done status, with the resolution date as a fallback. A prerequisite is \emph{unfinished at the start} of its dependent when it was not done at that time, including prerequisites never completed. Table~\ref{tab:funnel} reports the resulting counts.

\paragraph{Chronology and selection.} All timestamps are in UTC. A link documented at exactly the start of its dependent (26 cases) counts as known. Links documented shortly after the start are kept as discovered in the main analysis, and Section~\ref{sec:chrono} treats those recorded within one hour or one day as known instead. Only links still present in the dataset are observed: a link added and later removed leaves no trace in the current link list. The start of a ticket requires an in-progress status. 45{,}484 links have a dependent without one, 37{,}916 of which went to a done status directly, and these tickets are not part of the cohort. Every variable used to define groups or to adjust comparisons is known at the start of the ticket, except the time-varying exposures, which switch on at the documentation of the link.

\begin{table}[t]
\centering\small
\caption{Dependency links of the Public Jira Dataset by documentation time relative to the start of the dependent ticket.}
\label{tab:funnel}
\begin{tabular}{lr}\toprule
Stage & Links\\\midrule
Directed dependency links (blocks, depends, requires) & 71{,}292\\
Both tickets present in the dataset & 69{,}392\\
Dependent ticket has a recorded start & 23{,}908\\
Link documented at or before the dependent's start (known) & 12{,}162\\
\quad prerequisite not done at that start & 5{,}495\\
Link documented after the start, during the work & 10{,}109\\
\quad prerequisite not done at the dependent's start & 9{,}665\\
\quad\quad prerequisite ticket already existed at that start & 2{,}000\\
Link documented after the dependent was done & 1{,}187\\
Link without a documentation date & 450\\
 
\bottomrule\end{tabular}
\end{table}

\paragraph{Ticket cohort.} The unit of analysis is the dependent ticket with a recorded start. Each of the 13{,}303 such tickets is assigned at its start to one of four groups: ready at start (no unfinished prerequisite through any link), known prerequisite unfinished, discovered with an existing prerequisite, and discovered with a new prerequisite. A ticket with both a known unfinished prerequisite and a discovered one is counted in the known group. We exclude 247 tickets whose only unfinished prerequisite is linked without a documentation date. 569 tickets whose link to an unfinished prerequisite was documented only after they were done are kept as unexposed in the models, because the link played no part in their work. The analysis cohort has 13{,}056 tickets in 471 projects.

\paragraph{Outcomes.} Completion time is measured from the start, with censoring at the capture date of each repository. A blocked status is any of \emph{blocked}, \emph{on hold}, \emph{waiting}, \emph{waiting for dependency} or \emph{impeded}. Many workflows have no such status, so blocked outcomes are analysed only in the 22 projects where at least 1\% of started tickets, and at least ten tickets, ever entered one. 19 of them contain cohort tickets, with 3{,}586 tickets in total. Blocked time is the total time spent in such statuses after the start.

\paragraph{Statistical methods.} Median completion times are Kaplan-Meier estimates and completion proportions at 30 and 90 days are cumulative incidence estimates. Group comparisons use Cox proportional hazards models stratified by project and adjusted for the number of dependency links documented at the start of the ticket (0, 1, 2, 3 or more), and Mantel-Haenszel odds ratios for a blocked status within 90 days, stratified by project and number of documented dependencies. Discovered dependencies are time-varying exposures: a ticket contributes unexposed time until the first discovered link is documented and exposed time afterwards, in a counting-process formulation. Blocked status is modelled as a cause-specific hazard with completion as a censoring event. Confidence intervals are percentile intervals from 200 bootstrap samples of projects.

\section{Results: Where Dependency Blocking Comes From}
\subsection{RQ1: discovered dependencies outnumber known unfinished ones}
Of the 23{,}908 links whose dependent ticket has a recorded start, 12{,}162 were documented before that start and 11{,}296 after it (Table~\ref{tab:funnel}). 10{,}109 of the late links were recorded while the dependent was still in progress, and in 9{,}665 of them the prerequisite was unfinished when the dependent had started. At ticket level, 3{,}734 tickets started with a known unfinished prerequisite, whereas 4{,}457 acquired a link to an unfinished prerequisite during the work (Table~\ref{tab:arms}). In two thirds of the latter (2{,}930 tickets) the prerequisite did not yet exist when the work began. For these emergent prerequisites, the median time between the creation of the prerequisite ticket and the documentation of the link is 0.9 minutes: the prerequisite was created from within the dependent ticket at the moment the need appeared. The first discovered link is recorded a median of 6.0 days after the start (interquartile range 0.6 to 26.2 days), and 95.7\% of discovered prerequisites are still open when the link is recorded. A discovered prerequisite usually concerns a single ticket: only 3.8\% of them are linked to two or more dependents.

\begin{table}[t]
\centering\small
\setlength{\tabcolsep}{4pt}
\caption{Dependent tickets by situation at the start of the work. Median days to completion (Kaplan-Meier), share done within 30 and 90 days, and blocked statuses in the 22 projects whose workflow uses one.}
\label{tab:arms}\footnotesize\setlength{\tabcolsep}{2.7pt}
\begin{tabular}{lrrrrrrrr}\toprule
& & & \multicolumn{3}{c}{Completion} & \multicolumn{3}{c}{Projects with a blocked status}\\
\cmidrule(lr){4-6}\cmidrule(lr){7-9}
Situation at start & Tickets & Projects & Median d & 30 d (\%) & 90 d (\%) & Tickets & Blocked (\%) & Median d\\\midrule
Ready at start & 4{,}296 & 323 & 6.0 & 78.2 & 86.9 & 1{,}152 & 1.9 & 5.6\\
Known prerequisite unfinished & 3{,}734 & 319 & 16.7 & 62.0 & 76.9 & 1{,}027 & 5.8 & 13.0\\
Discovered, prerequisite existed & 1{,}527 & 230 & 31.1 & 48.9 & 69.1 & 433 & 22.2 & 14.8\\
Discovered, prerequisite new & 2{,}930 & 307 & 52.0 & 38.2 & 60.2 & 839 & 20.7 & 21.2\\
 
\bottomrule\end{tabular}
\end{table}

\subsection{RQ2: early starts against documented prerequisites are costly, and easy to mismeasure}\label{sec:bias}
Whether starting before a documented prerequisite is done is harmful depends on the group it is compared with, and two natural choices are wrong in opposite directions.

The first error uses information from the future. Table~\ref{tab:arms} compares early starts with tickets that had no unfinished prerequisite through \emph{any} link, including links documented after the start. This reference group excludes, by construction, every ticket that will later discover a dependency, and those are the tickets that are blocked most often. Membership in the group depends on what happens after the start.

The second error mixes tickets that are not comparable. Taking as reference every ticket without a known unfinished prerequisite at the start avoids the future, but it puts together tickets whose dependencies were documented before the start and tickets whose dependencies were documented only later. The latter are themselves slow, and the comparison hides the difference: 62.0\% of early starts are done within 30 days, against 60.1\% for this mixed reference.

\begin{figure}[t]
\centering\includegraphics[width=0.98\linewidth]{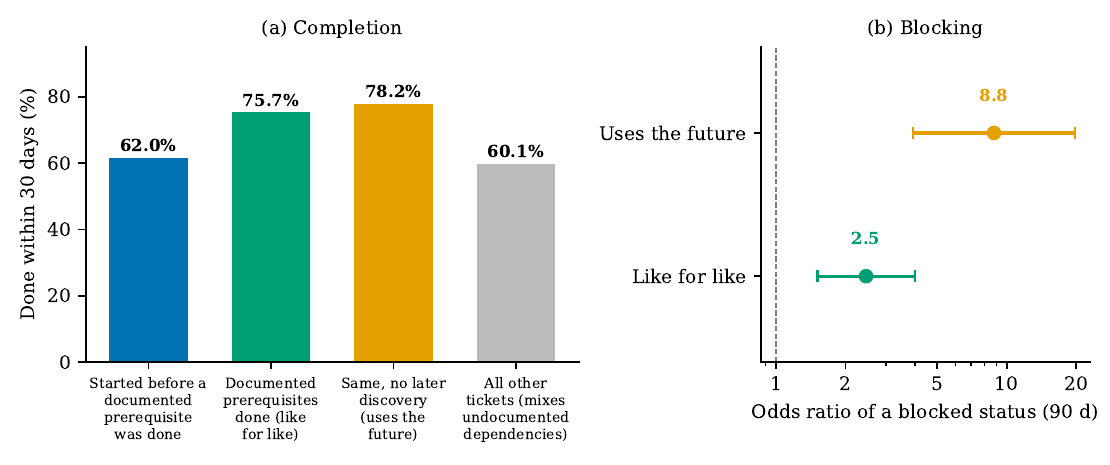}
\caption{Early starts against documented prerequisites under three reference groups. (a) Share done within 30 days. A reference mixing tickets whose dependencies were not documented at the start hides the difference. A reference that uses later information exaggerates it. (b) Odds ratio of a blocked status within 90 days, with 95\% intervals.}
\label{fig:cond}
\end{figure}

The comparison that answers the question is like for like: among the 7{,}901 tickets with at least one dependency documented at their start, those started while a documented prerequisite was unfinished (3{,}734) against those started when every documented prerequisite was done (4{,}167). Both groups are defined from information available at the start, and models are adjusted for the number of documented dependencies. Early starts are then clearly costly (Table~\ref{tab:bias}, Figure~\ref{fig:cond}). They are done within 30 days in 62.0\% of cases against 75.7\%, with a median of 16.7 days against 7.0, a hazard ratio of completion of 0.80 [0.74, 0.87], and they are blocked more often (5.8\% against 2.7\%, odds ratio 2.46 [1.51, 3.99]). Requiring in addition that the reference tickets discover no dependency later, which uses information from after the start, inflates the blocking odds ratio to 8.81.

\begin{table}[t]
\centering\small
\setlength{\tabcolsep}{3.5pt}
\caption{Tickets with at least one dependency documented at their start: started while a documented prerequisite was unfinished (3{,}734 tickets) against two reference groups. Hazard ratio of completion (below one: slower completion) from Cox models stratified by project and adjusted for the number of documented dependencies, odds ratio of a blocked status within 90 days (Mantel-Haenszel, strata of project and number of documented dependencies, projects with a blocked status). 95\% project-bootstrap intervals.}
\label{tab:bias}
\begin{tabular}{p{4.6cm}rrrcc}\toprule
& & \multicolumn{2}{c}{Done in 30 d (\%)} & & \\\cmidrule(lr){3-4}
Reference group & Tickets & Exposed & Reference & HR completion & OR blocked\\\midrule
Documented prerequisites all done at start & 4{,}167 & 62.0 & 75.7 & 0.80 [0.74, 0.87] & 2.46 [1.51, 3.99]\\
Same, and no dependency discovered later (uses later information) & 3{,}862 & 62.0 & 78.2 & 0.75 [0.70, 0.84] & 8.81 [3.93, 19.73]\\
 
\bottomrule\end{tabular}
\end{table}

Early starts are nevertheless not always a mistake. 39.4\% of these tickets were completed before their prerequisite was done, which means that the documented dependency was not hard for them, and the median time from their start to the completion of their prerequisite is 13.8 days of possible parallel work. A readiness rule therefore helps most when it distinguishes hard prerequisites from soft ones.

\subsection{RQ2: discovered dependencies are where blocking concentrates}
Discovered dependencies are associated with even more blocking. In projects with a blocked status, 22.2\% of tickets with a discovered declarable dependency and 20.7\% of tickets with an emergent one entered a blocked status, against 1.9\% of ready tickets and 5.8\% of tickets started against a documented prerequisite (Table~\ref{tab:arms}). With exposure starting at the documentation of the link, and adjustment for the number of dependencies documented at the start, the cause-specific hazard of a first blocked status is multiplied by 2.16 [1.01, 2.87] after the discovery of a declarable dependency and by 3.13 [1.40, 3.70] after the discovery of an emergent one (Table~\ref{tab:hr}). The hazard ratio for a documented unfinished prerequisite at the start is 2.02, with a wide interval [0.72, 2.73], in line with the like-for-like odds ratio of Section~\ref{sec:bias}. The blocked status and the dependency link are recorded together: 67\% of the blocked statuses of discovered-dependency tickets occur within two days of the documentation of the link. The discovery of the missing prerequisite and the blocking of the work are the same event.

\begin{table}[t]
\centering\small
\caption{Cause-specific hazard ratios of a first blocked status (19 projects, 3{,}586 tickets, 353 blocked events), Cox model stratified by project with discovered dependencies as time-varying exposures, adjusted for the number of dependencies documented at the start. 95\% project-bootstrap intervals.}
\label{tab:hr}
\begin{tabular}{lcc}\toprule
Exposure & Hazard ratio & 95\% interval\\\midrule
Known prerequisite unfinished at start & 2.02 & [0.72, 2.73]\\
After discovery, prerequisite existed & 2.16 & [1.01, 2.87]\\
After discovery, prerequisite new & 3.13 & [1.40, 3.70]\\
 
\bottomrule\end{tabular}
\end{table}

\begin{figure}[t]
\centering\includegraphics[width=0.95\linewidth]{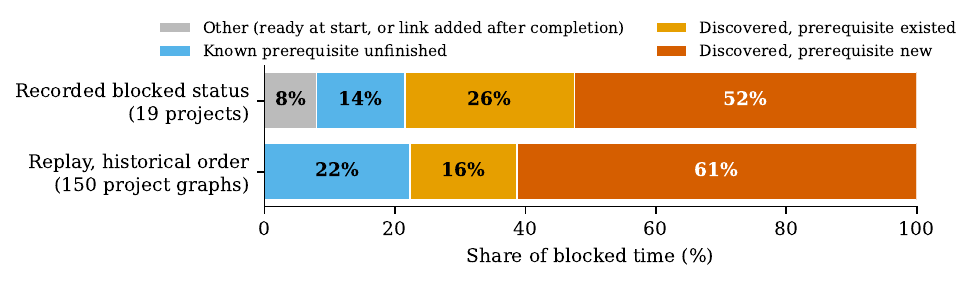}
\caption{Share of blocked time by situation at the start of the work. Top: time recorded in blocked statuses in the 19 projects whose workflow uses one. Bottom: blocked work in progress in the replay under historical order, attributed to the class of the blocking link.}
\label{fig:sources}
\end{figure}

Because discovered dependencies are both frequent and strongly associated with blocking, they account for most of the blocked time (Figure~\ref{fig:sources}). 26.0\% of the recorded blocked time is spent by tickets with a discovered declarable dependency and 52.5\% by tickets with an emergent one, together 78.5\%, while tickets started against a documented prerequisite account for 13.5\%. Discovered prerequisites are also more often hard: 71.6\% (declarable) and 77.1\% (emergent) of these dependents were completed only after their prerequisite, against 60.6\% for documented prerequisites.

Completion is a different matter. Once a discovered link has been recorded, the dependent completes at a higher rate than other tickets still open at the same age (hazard ratios 1.8 and 2.5), because recording the missing prerequisite usually means that someone is now working on it. The median time from the documentation of the link to the completion of the prerequisite is 11.5 days. The observational data therefore establish that discovered dependencies are where blocking concentrates, but they cannot tell how much faster the work would have been had the dependency been known earlier. The replay addresses that question.

\subsection{Robustness to the timing of documentation}\label{sec:chrono}
A link recorded shortly after the start may have been known at the start and simply entered a little later. Of the 11{,}296 links documented after the start of their dependent, 3.3\% were recorded within one minute, 14.8\% within one hour and 26.2\% within one day. Table~\ref{tab:chrono} repeats the main estimates when links recorded within one hour or one day of the start are treated as known at the start. More links then count as documented, so the early-start group grows and the discovered groups shrink. The conclusions do not change. Early starts against documented prerequisites remain slower (hazard ratio 0.79) and more often blocked (odds ratio 3.0 and 3.9). Discovered dependencies keep hazard ratios of blocking between 2.2 and 3.8 and still account for 65\% to 79\% of the recorded blocked time. In the replay, the declared path removes 45\% to 49\% of blocked work.

\begin{table}[t]
\centering\footnotesize
\setlength{\tabcolsep}{3pt}
\caption{Sensitivity to the documentation-time threshold. Tickets started against a documented unfinished prerequisite and tickets with a discovered dependency, like-for-like hazard ratio of completion and odds ratio of blocking, time-varying hazard ratios of blocking after discovery (declarable, emergent), share of recorded blocked time in discovered-dependency tickets, and reduction of blocked work in the replay by GD and GDR.}
\label{tab:chrono}
\begin{tabular}{p{4.0cm}rrcccccrr}\toprule
& \multicolumn{2}{c}{Tickets} & \multicolumn{2}{c}{Early start} & \multicolumn{2}{c}{HR after discovery} & & \multicolumn{2}{c}{Replay (\%)}\\\cmidrule(lr){2-3}\cmidrule(lr){4-5}\cmidrule(lr){6-7}\cmidrule(lr){9-10}
Threshold & Early & Discov. & HR & OR & Decl. & Emerg. & Share (\%) & GD & GDR\\\midrule
Main (documented at or before start) & 3{,}734 & 4{,}457 & 0.80 & 2.46 & 2.16 & 3.13 & 78.5 & 43.5 & 45.0\\
Within 1 hour after start counts as known & 4{,}387 & 3{,}820 & 0.79 & 2.96 & 2.30 & 3.26 & 75.8 & 45.2 & 46.6\\
Within 1 day after start counts as known & 5{,}130 & 3{,}101 & 0.79 & 3.92 & 3.04 & 3.80 & 65.1 & 47.1 & 48.6\\
 
\bottomrule\end{tabular}
\end{table}

\section{Replay of Declared, Readiness-Aware Development Paths}
\subsection{Design}
\paragraph{Graphs.} For each Jira project we form the graph of tickets that are endpoints of internal dependency links and have a recorded start and completion. 150 project graphs from 14 repositories have at least ten such tickets, with 13{,}788 tickets and 9{,}657 links: 5{,}855 known, 1{,}204 declarable and 2{,}598 emergent. Links that would close a cycle are dropped in order of documentation.

\paragraph{Work and capacity.} Each ticket arrives at its historical start time and needs its historical duration of work. For a dependent completed after a prerequisite that it overlapped, the overlap is removed, so that waiting already contained in the record is not counted twice. Durations are bounded between 0.25 and 180 days. The number of workers of each graph is calibrated: it is the smallest number for which the historical-order policy reproduces the recorded mean lead time of the graph within 10\%. The median is two workers (interquartile range 2 to 4). With this calibration the replayed mean lead time is 49.1 days against 52.2 recorded, and the rank correlation of the two across graphs is 0.97.

\paragraph{Dependency semantics.} A hard dependency prevents the dependent from completing before its prerequisite is done, whatever anyone knows. A link is hard with probability 0.6, the share of dependents that were completed only after their prerequisite in the data (Section~\ref{sec:bias}). A discovered dependency becomes known to the simulated team when the dependent has been in progress for as long as it had been in history when the link was recorded. If the prerequisite is then unfinished and the link is hard, the dependent is suspended, its worker is released, and it resumes after the prerequisite is done with a resumption cost of half a day. A running ticket that reaches the end of its work with a hard prerequisite unfinished is suspended in the same way. No penalty is assigned to early starts: blocking arises only from the dependency structure, the durations and the capacity.

\paragraph{Policies.} All policies dispatch work to free workers when tickets arrive, complete or are unblocked, and suspended tickets resume first.
\begin{itemize}
\item \textbf{H}, historical order: first arrived, first started, with no dependency rule.
\item \textbf{R}, ranking only: ODP-style ranking with no dependency rule.
\item \textbf{T}, topological execution: start when every known prerequisite has started.
\item \textbf{G}, readiness gate: start when every known prerequisite is done.
\item \textbf{GD}, gate with dependency review: as G, and declarable dependencies are known from the arrival of the dependent, as they would be after a review at the start of a Wave.
\item \textbf{GDR}, gate, review and ODP-style ranking: as GD, eligible tickets ranked by the distance $d=\mathrm{ERS}/\mathrm{BVS}$ with $\mathrm{ERS}=1+w/\tilde w$, where $w$ is the effort and $\tilde w$ its median, and $\mathrm{BVS}=1+$ the number of known descendants, the value of the work it unlocks. The historical duration used as effort is not known in advance, so three variants degrade it. \textbf{GDRn} and \textbf{GDRn2} multiply it by a log-normal error of standard deviation one and two, the latter putting one estimate in three off by a factor of more than seven. \textbf{GDRh} uses no ticket-level estimate at all: the effort of a ticket is the median work of the tickets of the same graph completed before it arrived. \textbf{GDU} ranks by unlock value only.
\item \textbf{O}, oracle gate: every link known from arrival, including emergent prerequisites that did not yet exist. It is not a feasible policy and serves as a bound.
\end{itemize}
GDR is an instantiation of the ODP rule with proxies for its scores, not the native implementation, which requires D-POAF value and effort-risk assessments that public trackers do not contain.

\paragraph{Outcomes.} The primary outcome is blocked work in progress: the total time started tickets spend suspended waiting for a prerequisite. The secondary outcome is the mean lead time from arrival to completion. Each policy is run with five seeds for the hardness of links, and results are paired with policy H on the same graph and seed. Intervals are percentile intervals from 1{,}000 bootstrap samples of graphs. Sensitivity runs vary capacity, the share of hard links and the resumption cost.

\subsection{RQ3: what a declared path prevents}
Under historical order the 150 graphs accumulate 117{,}119 blocked ticket-days. 22.3\% of them are caused by known links, 16.4\% by declarable links and 61.3\% by emergent links (Figure~\ref{fig:sources}, bottom), close to the distribution of recorded blocked time.

\begin{table}[t]
\centering\small
\setlength{\tabcolsep}{3.5pt}
\caption{Replay of 150 project graphs against historical order (main configuration). Reduction of blocked work in progress and change of mean lead time, with 95\% bootstrap intervals over graphs, and share of graphs with less or more blocked work.}
\label{tab:replay}\footnotesize
\begin{tabular}{llccrr}\toprule
& & Blocked work & Mean lead & \multicolumn{2}{c}{Graphs (\%)}\\\cmidrule(lr){5-6}
Policy & & reduction (\%) & time change (\%) & less & more\\\midrule
Ranking only, no dependency rule & R & $-$0.6 [$-$1.9, 0.8] & $-$14.6 [$-$18.9, $-$9.4] & 34 & 29\\
Topological (prerequisites started) & T & 11.7 [7.0, 16.7] & $+$1.9 [$+$0.7, $+$3.0] & 65 & 2\\
Readiness gate (known prerequisites done) & G & 24.6 [16.8, 32.8] & $+$5.6 [$+$3.5, $+$7.4] & 84 & 3\\
Gate with dependency review at arrival & GD & 43.5 [35.6, 51.9] & $+$8.9 [$+$6.7, $+$10.9] & 90 & 1\\
Gate, review and ODP ranking & GDR & 45.0 [37.4, 53.0] & $-$5.5 [$-$10.7, $+$0.6] & 94 & 1\\
Same, noisy effort ($\sigma=1$) & GDRn & 45.0 [37.2, 52.9] & $-$4.2 [$-$9.2, $+$1.3] & 94 & 1\\
Same, very noisy effort ($\sigma=2$) & GDRn2 & 44.3 [36.6, 53.0] & $-$2.0 [$-$6.6, $+$3.3] & 93 & 2\\
Same, effort from past tickets only & GDRh & 39.5 [31.3, 49.4] & $+$11.5 [$+$6.9, $+$14.9] & 89 & 4\\
Gate, review, unlock-value ranking only & GDU & 40.6 [32.8, 49.5] & $+$10.9 [$+$7.5, $+$13.4] & 91 & 2\\
Oracle gate (all links known at arrival) & O & 100.0 [100.0, 100.0] & $+$20.0 [$+$15.6, $+$23.5] & 99 & 0\\
 
\bottomrule\end{tabular}
\end{table}

\begin{figure}[t]
\centering\includegraphics[width=0.8\linewidth]{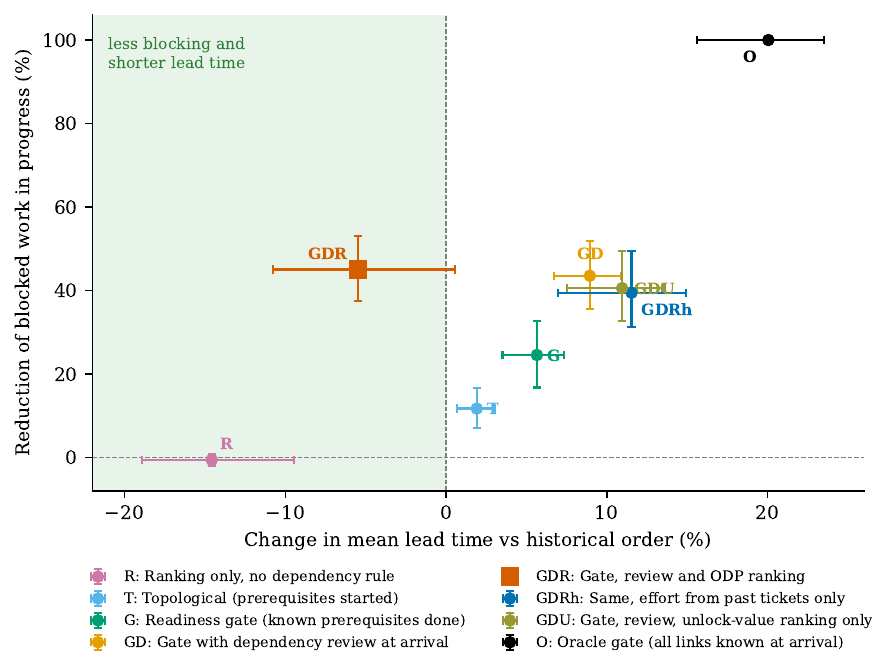}
\caption{Reduction of blocked work in progress against the change of mean lead time, relative to historical order, with 95\% bootstrap intervals. Policies at the top left reduce blocking without slowing delivery.}
\label{fig:tradeoff}
\end{figure}

Table~\ref{tab:replay} and Figure~\ref{fig:tradeoff} give the results. Each element of a declared development path removes a distinct part of the blocked work.
\begin{itemize}
\item \textbf{Ordering alone does not help.} Ranking without a dependency rule (R) shortens lead time by 14.6\% but leaves blocked work unchanged. Topological execution (T) removes 11.7\%.
\item \textbf{The readiness gate removes a quarter.} G removes 24.6\% [16.8, 32.8] of blocked work and reduces it in 84\% of graphs, at the cost of a 5.6\% longer mean lead time, because ready work waits for its prerequisites instead of starting early.
\item \textbf{Declaring dependencies at the start removes almost half.} GD removes 43.5\% [35.6, 51.9]. The 1{,}204 declarable links are 12\% of all links but cause 16\% of blocked work, and declaring them also prevents knock-on blocking. The lead time cost rises to 8.9\%.
\item \textbf{ODP-style ranking removes the lead time cost, if effort is estimated.} GDR removes 45.0\% [37.4, 53.0] of blocked work, reduces it in 94\% of graphs and increases it in one graph out of 150, while mean lead time is 5.5\% shorter than under historical order [$-$10.7, $+$0.6]. The reduction of blocked work does not depend on effort estimates: it stays between 39.5\% and 45.0\% in every variant. The apparent mean lead-time gain is uncertain because its interval includes zero. It persists as a point estimate with noisy retrospective estimates (GDRn $-$4.2\%, GDRn2 $-$2.0\%), but with estimates learned from past tickets only (GDRh) or with unlock value only (GDU), lead time is approximately 11\% longer than under historical order, as with the gate alone.
\item \textbf{The rest is out of reach of any plan.} Under GDR all remaining blocked work is caused by emergent prerequisites. Only the infeasible oracle O removes it, and it lengthens lead time by 20\%, because gating everything costs parallel work.
\end{itemize}

\begin{table}[t]
\centering\small
\caption{Sensitivity of the replay: reduction of blocked work (\%) and change of mean lead time (\%) against historical order.}
\label{tab:sens}
\begin{tabular}{p{6.4cm}ccc}\toprule
Configuration & G & GD & GDR\\\midrule
Main (calibrated capacity, 60\% hard links, 0.5 day resumption) & 24.6 / $+$5.6 & 43.5 / $+$8.9 & 45.0 / $-$5.5\\
Capacity $\times 0.75$ & 23.9 / $+$1.0 & 41.4 / $+$2.4 & 45.7 / $-$49.2\\
Capacity $\times 1.5$ & 25.4 / $+$9.1 & 44.8 / $+$13.7 & 44.8 / $+$13.1\\
30\% of links hard & 22.7 / $+$8.1 & 41.4 / $+$12.7 & 43.2 / $-$2.6\\
All links hard & 26.6 / $+$2.6 & 47.1 / $+$3.1 & 49.0 / $-$10.2\\
No resumption cost & 24.5 / $+$5.9 & 43.5 / $+$9.4 & 45.0 / $-$5.0\\
Resumption cost 2 days & 24.6 / $+$4.9 & 43.6 / $+$7.5 & 45.1 / $-$7.2\\
 
\bottomrule\end{tabular}
\end{table}

These conclusions are stable (Table~\ref{tab:sens}, and Table~\ref{tab:chrono} for the documentation threshold). The reduction of blocked work stays between 23\% and 27\% for G, 41\% and 47\% for GD and 43\% and 49\% for GDR across capacities from 0.75 to 1.5 times the calibrated value, shares of hard links from 30\% to 100\% and resumption costs from zero to two days. The lead time effect of ranking depends on congestion: with fewer workers, ranking shortens lead time strongly, and with 50\% more workers than calibrated it no longer compensates for the waiting imposed by the gate. Results by repository are in the public archive, and the reduction obtained by GDR is positive in all 14 repositories, between 26\% and 79\%.

\section{Discussion: What a Development Path Can Promise}
\paragraph{Two sources of blocking, two remedies.} Starting before a documented prerequisite is done has a measurable cost: compared like for like, these tickets complete about 20\% more slowly and are blocked more than twice as often. A readiness check addresses this source. But the larger share of blocking comes from dependencies that appear during the work, and in a third of these cases the prerequisite was already there to be seen. Early identification addresses that source. Measuring either effect requires defining comparison groups at the start of the work, since a reference group built with later information multiplies the apparent risk of blocking more than threefold.

\paragraph{What an explicit path adds.} A precedence-valid ODP path makes the declared dependency graph the input of the plan, places every declared prerequisite before its dependents, and explains the order through its distance and tie-break rule \citep{articleB}. The replay separates three mechanisms. A readiness gate on declared dependencies removes about a quarter of blocked work. A dependency review when work enters the plan, which is what the initialisation of a Wave requires, almost doubles this. In the main replay, ranking eligible work by an ODP-style distance offsets the mean lead-time cost of waiting when the effort proxy is informative, but this result is uncertain and is not reproduced with past-only effort estimates. Together these mechanisms reduce modelled blocked work by about 45\%, without establishing shorter delivery times. The ODP thus contributes the explicit, ordered and explainable organisation of declared dependencies, while the early identification of dependencies and the readiness check produce most of the reduction of blocked work. None of them anticipates a dependency on work that does not yet exist. For that share, which is the majority, the remedy is fast replanning: recording the new prerequisite, re-evaluating the path and recording a human decision when work continues regardless.

\paragraph{Practical recommendations.} Record dependencies when work enters a Wave, with a short justification and a date. Treat a dependency documented after the start as an event that triggers replanning rather than as administrative housekeeping. Gate on hard prerequisites, and allow declared soft dependencies to overlap, since 39\% of tickets started against a documented prerequisite were completed before it. Estimate effort for each Feature Block, because ranking only shortens lead time when it can tell short work from long work. Monitor the share of discovered dependencies whose prerequisite already existed: it measures how much the planning review is missing.

\section{Threats to Validity}
\paragraph{Construct validity.} Statuses are proxies. An in-progress status is not the moment work began, a done status is not proof that a component was usable, and a blocked status is used by few workflows, which is why blocked outcomes are analysed in 22 projects only. A link documented after the start records when the dependency was written down, not necessarily when it was first known. The coincidence of blocked statuses and link documentation, and the creation of emergent prerequisites less than a minute before their link, indicate that for these tickets documentation and discovery are close. Link phrases may be used loosely, links removed before the data were captured are not observed, and the share of links that are hard is estimated from completion order, not from a manual review.

\paragraph{Internal validity.} The observational comparisons are associations. Groups are defined from information available at the start, and discovered dependencies enter the models as time-varying exposures, which avoids the conditioning error discussed in Section~\ref{sec:bias}, and adjustment uses only the dependencies documented at the start, but unmeasured differences between tickets, such as their size or their type, are not controlled. Tickets that never entered an in-progress status are excluded, so the results describe work that a team explicitly started. Blocked outcomes rest on 353 events in 19 projects, and the bootstrap intervals over projects are wide. The completion hazard after discovery is higher than that of other open tickets, which shows that these hazard models do not measure the delay a discovery causes.

\paragraph{Replay validity.} Durations are historical calendar durations and include waiting not related to dependencies. Capacity is calibrated on lead time, not observed. The simulated team discovers dependencies at their historical lag, which assumes that discovery depends on the work done and not on the calendar. The ranking uses proxies for value and effort, and its main variant uses historical durations as effort estimates, which a team would not know in advance. The variants with noisy and history-based estimates show which conclusions depend on this. The oracle policy is not feasible. The replay compares policies on the same work, it does not predict the behaviour of a team using D-POAF.

\paragraph{External validity.} The data are public open-source and company-hosted Jira repositories up to early 2022, and the cohort contains only work whose dependencies someone recorded as tracker links. Results may differ in organisations with other planning practices.

\section{Conclusion}
In 16 public Jira repositories, dependencies that surface during the work are more frequent than documented prerequisites left unfinished, and they account for most of the recorded blocked time. Starting before a documented prerequisite is done also has a cost, about 20\% slower completion and two and a half times the odds of blocking, but measuring it requires comparison groups defined at the start of the work: groups built with later information exaggerate the cost severalfold, and groups that mix in undocumented dependencies hide it. A replay with historical durations and calibrated capacity shows that a development path built from declared dependencies, with a readiness gate and a dependency review when work enters the plan, removes about 44\% of blocked work in progress, and that ODP-style ranking can offset waiting costs in the main replay, although the lead-time interval includes zero and this benefit disappears with past-only effort estimates. The remaining blocked work comes from prerequisites that did not exist when the work started. An explicit development path organises the dependencies that are declared, and the earlier they are identified and the more consistently readiness is checked, the more blocking it prevents.

\section*{Availability, Ethics and Competing Interests}
The Public Jira Dataset is publicly available under CC BY 4.0 \citep{publicjira}. Aggregate results, the tables and figures of this article, and results by repository and policy are included in an accompanying public Zenodo archive, version 1.0, DOI: \url{https://doi.org/10.5281/zenodo.25302912}. The extraction and analysis scripts and the intermediate ticket-level files form a restricted verification package available to reviewers on request. They contain no ticket text and no personal data beyond the anonymised identifiers of the source dataset. No D-POAF platform code is used or included. The authors develop D-POAF, and Inovionix works on tools implementing parts of this framework. Results that do not favour the framework are reported in full. The authors declare no other competing interests.

\clearpage
\appendix
\section{Definitions Used by the Extraction}
\paragraph{Statuses.} In-progress statuses: in progress, in development, development, in implementation, implementing, doing, coding, work in progress. Done statuses: done, resolved, closed, complete, completed, finished, fixed. Blocked statuses: blocked, on hold, on-hold, waiting, waiting for dependency, impeded. Matching is case-insensitive on the status name recorded in the changelog.

\paragraph{Link phrases.} Prerequisite to dependent: blocks, precedes, is prerequisite for, is required by, is depended on by. Dependent to prerequisite: is blocked by, depends on, is dependent on, is preceded by, requires, is waiting for. Other phrases, including ``relates to'', are not used.

\paragraph{Documentation time.} The earliest changelog record of either ticket in which the key of the other ticket appears in the new value of a link field and not in the old value. Links without such a record have no documentation date (450 links with a started dependent).

\paragraph{Projects with a blocked status.} Projects with at least 50 started tickets, at least ten tickets that ever entered a blocked status, and a ratio of the latter to the former of at least 1\%.
\end{document}